\documentclass[amsmath,amssymb,aps,reprint,prl,superscriptaddress,floatfix]{revtex4-2}
\usepackage{physics}
\usepackage{graphicx}
\usepackage{hyperref}
\usepackage{dcolumn}
\usepackage{bm}
\usepackage{xcolor}

\hypersetup{
    colorlinks=true,
    linkcolor=blue!70!black,
    citecolor=blue!70!black,
    urlcolor=blue!70!black
}

\graphicspath{{../figures/}}

\newcommand{\ii}{\mathrm{i}}
\newcommand{\ee}{\mathrm{e}}

\begin{document}

\title{Interferometric Metrology of Spatiotemporal Free-Electron Vortices}

\author{Jing Li}
\affiliation{State Key Laboratory for Mesoscopic Physics, School of Physics, Peking University, Beijing 100871, China}

\author{Wu Wen}
\affiliation{State Key Laboratory for Mesoscopic Physics, School of Physics, Peking University, Beijing 100871, China}

\author{Yiqi Fang}
\email{Yiqi.fang@pku.edu.cn}
\affiliation{State Key Laboratory for Mesoscopic Physics, School of Physics, Peking University, Beijing 100871, China}

\author{Yunquan Liu}
\email{Yunquan.liu@pku.edu.cn}
\affiliation{State Key Laboratory for Mesoscopic Physics, School of Physics, Peking University, Beijing 100871, China}
\affiliation{Collaborative Innovation Center of Extreme Optics, Shanxi University, Taiyuan, Shanxi 030006, China}
\affiliation{Peking University Yangtze Delta Institute of Optoelectronics, Nantong, Jiangsu 226010, China}

\date{\today}

\begin{abstract}
Electron vortices have broad applications, but nearly all prior studies address only transverse phase singularities with longitudinal orbital angular momentum. Here, we show how to generate and characterize electron vortices in the space--time plane through two-stage electron--photon interactions. In our scheme, a near-field spatiotemporal optical vortex (generator) imprints space--time phase winding onto each energy sideband of a free-electron wavepacket via stimulated free-electron--photon interaction. We show that a second near-field spatiotemporal optical vortex (analyzer) with matched topological charge can read out the topological charge of the electrons. Importantly, global phase unwinding across multiple sidebands recovers inter-sideband quantum coherences, enabling reconstruction of the electron density matrix with $99.7\%$ fidelity in the basis of transverse angular momentum.
This work establishes a space--time topological degree of freedom for matter-wave vortices, opening avenues for multidimensional matter-wave tomography and selective sensing of ultrafast chiral near fields.
\end{abstract}

\maketitle
The ability to control electron phase is of great importance for fundamental studies and applications, including electron microscopy~\cite{Tonomura1987,Schwartz2019a}, electron diffraction~\cite{Freimund_2001,garciadeabajo2016,Lin2024}, and free-electron quantum optics~\cite{Ruimy2025,li2026rmp}. Electron phase modulation is essential in both the temporal and spatial domains and has been extensively studied in each domain separately.
In the temporal domain, for example, the phase modulation can be realized by stimulated free-electron--photon interaction~\cite{Barwick2009,Feist2015}, where electrons coherently exchange integer photon quanta with optical near fields~\cite{Dahan_2020,Kfir2020,Wang_2020,Henke2021,Li2024} to form discrete energy sidebands and therefore attosecond pulse trains for sub-laser-cycle near-field microscopy~\cite{Priebe_2017,Morimoto2017,Nabben2023,gaida2024attosecond}.
In the spatial domain, electron transverse phase modulation enables the correction of electron beam aberration~\cite{Haider1998,Konecna2020,Kozak2025} and generates electron vortices with longitudinal orbital angular momentum through static phase masks~\cite{uchida2010,verbeeck2010,mcmorran2011}, magnetic needle tips~\cite{Beche2014}, or optical near fields~\cite{Cai2018,Vanacore2019}. 
However, it remains unclear how to modulate and characterize the phase of an electron wavepacket in the space--time plane.

In optics, spatiotemporal optical vortices (STOVs) have recently been realized, which feature phase singularities in the space--time domain and carry transverse orbital angular momentum~\cite {Bliokh2012,Jhajj2016,Hancock2019,Chong2020,Bliokh2021,Wan2023a,Rego2019Science}. STOVs have attracted considerable interest in nonlinear optics~\cite{Hancock2021,Gui2021NP,MilchbergPRL2024}, strong-field atomic physics~\cite{Fang2021PRL,MartnHernndez2025,Fang2025}, and light--matter interactions~\cite{Mazanov2022,MilchbergPRX2024,Chen2026PRL}. Such emergent chiral structures have also been realized or proposed in acoustic waves~\cite{liu2025generation} and water waves~\cite{smirnova2024water}, but not yet in electron waves.
Creating electron counterparts of spatiotemporal optical vortices could extend transverse orbital angular momentum to atomic length scales, opening new opportunities in electron microscopy and diffraction. 
However, methods for generating~\cite{uchida2010,verbeeck2010,mcmorran2011,Beche2014,lloyd2017,Vanacore2019} and characterizing~\cite{Saitoh2013,Grillo2017,Tavabi2021} conventional electron vortices do not directly apply to spatiotemporal electron vortices.
Their realization calls for new approaches to imprint and diagnose complex phase structures of electron wavepackets in the spatiotemporal domain.

In this Letter, we propose a two-stage free-electron--photon interaction scheme to generate and characterize spatiotemporal free-electron vortices.
At the first stage (generator), using total internal reflection inside a diamond mesa, one can generate an evanescent near-field STOV.
Free electrons coherently interact with this near field and acquire a spatiotemporally twisted partial wave in each energy sideband.
The electrons then propagate across free space to a second diamond mesa and interact with a second near-field STOV (analyzer).
These two successive interactions establish a Ramsey-type free-electron spatiotemporal interferometer, in which distinct quantum pathways to a specific photon-order sideband interfere in both space and time.
When the two stages carry matched topological charges, this interference produces high-contrast fringes in the energy spectrum from which both the topological charge and the inter-sideband quantum coherences can be read out directly.
This scheme can also be extended to generate and characterize electron vortices whose orbital angular momentum points along arbitrary directions in three-dimensional space.

\begin{figure}[t]
    \centering
    \includegraphics[width=\linewidth]{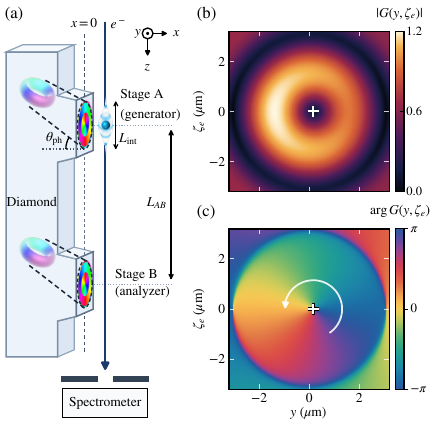}
    \caption{(a) Schematic of our Ramsey-type free-electron spatiotemporal interferometer.
    A free-electron wavepacket successively interacts with two near-field STOVs on two raised diamond mesas in an aloof geometry.
    These two near-field STOVs, generated by total internal reflection of two phase-locked free-space STOVs inside the diamond, serve as the vortex generator (Stage~A) and analyzer (Stage~B) before an electron spectrometer records the energy spectrum.
    (b),(c) Amplitude (b) and phase (c) of the simulated electron--STOV coupling coefficient $G(y,\zeta_e)$ at $x = 110~{\rm nm}$. White crosses, spatiotemporal singularity. White arrow, $+2\pi$ circulation.}
    \label{fig:1}
\end{figure}

Figure~\ref{fig:1}(a) illustrates the geometry of our two-stage free-electron spatiotemporal interferometer, in which two near-field STOVs at Stage~A and Stage~B serve as the vortex generator and analyzer, respectively, before an electron spectrometer records the energy spectrum.
In our scheme, a $200~{\rm keV}$ free-electron wavepacket travels along $+z$ in vacuum ($x > 0$) at an aloof distance of $110~{\rm nm}$ above two raised diamond mesas ($x = 0$, dashed line).
These two raised mesas confine the electron--photon interaction to two local regions, so that the electron beam stays far from the diamond surface between the two stages and remains unaffected by multiple internal laser reflections.
Each mesa has a length $L_{\rm int} = 25~\mu{\rm m}$ along $+z$, which sets the interaction length so that moderate optical fields yield strong modulation with minimal dispersion walk-off.
The two mesas are separated center-to-center by $L_{AB} = 1.5~{\rm mm}$, which spatially isolates the two STOV laser beams for independent control while free-space electron dispersion across the drift region remains weak.

Inside the diamond, two phase-locked $p$-polarized free-space STOVs at central wavelength $\lambda_0 = 800~{\rm nm}$ (angular frequency $\omega_0$) illuminate the two mesas at internal angle $\theta_{\rm ph} \approx 37^\circ$ and undergo total internal reflection to form evanescent near fields in vacuum~\cite{Dahan_2020}. 
Firstly, We concentrate on the free-electron --STOV interaction at Stage A, $i.e$ the generator.
At $\theta_{\rm ph}$, the carrier phase velocity along $+z$ matches the group velocity $v_e$ of the electron wavepacket for coherent energy exchange.
Within the nonrecoil approximation in co-moving coordinates $\bm{r} = (x, y, \zeta_e = z - v_e t)$, where $\zeta_e$ is the longitudinal coordinate relative to the wavepacket center, the dimensionless coupling coefficient across Stage~A reads~\cite{SM}
\begin{equation}
    G(\bm{r}) = \frac{\ii e}{\hbar}\,\ee^{-\ii q_e\zeta_e}\!\int_{-L_{\rm int}/2}^{L_{\rm int}/2}\!\dd z\!\int_0^\infty\!\frac{\dd\omega}{2\pi}\,\frac{\tilde{E}_z}{\omega}\,\ee^{-\ii\omega(z-\zeta_e)/v_e}.
    \label{eq:Geff_main}
\end{equation}
Here, $e$ is the magnitude of the elementary charge, and $\tilde{E}_z(x,y,z,\omega)$ is the Fourier component of the longitudinal electric field.
Unlike monochromatic electron--light interactions, Eq.~\eqref{eq:Geff_main} sums the contributions of all frequency components $\omega$ in the STOV pulse, while the prefactor $\ee^{-\ii q_e\zeta_e}$ with $q_e = \omega_0/v_e$ removes the rapid carrier oscillation so that the topological phase singularity appears clearly in $G(\bm{r})$.
Although the STOV pulse is broadband and optical dispersion in the diamond makes the group velocity differ slightly from $v_e$, the wavepacket walk-off across $L_{\rm int}$ remains small enough across the entire spectrum that the space--time phase singularity transfers onto $G(\bm{r})$ in Eq.~\eqref{eq:Geff_main}.

Figures~\ref{fig:1}(b) and \ref{fig:1}(c) show the amplitude and phase of the simulated electron--STOV coupling coefficient $G(y,\zeta_e)$ in the $(y,\zeta_e)$ plane at $x = 110~{\rm nm}$ for $\ell_A = +1$, with the peak of the coupling strength set to $|G|_{\rm peak} = 1.2$. The coupling vanishes at the spatiotemporal singularity of the near-field STOV (white crosses), which produces a ring-shaped amplitude distribution in Fig.~\ref{fig:1}(b) and a phase singularity at the same position in Fig.~\ref{fig:1}(c). The coupling is slightly stronger on the $y < 0$ side due to optical dispersion and slower evanescent decay at lower frequencies.
Around the singularity, the phase of $G(y,\zeta_e)$ winds smoothly by $+2\pi$ and inherits the phase structure of the near-field STOV, which shows that the near-field STOV modulates the electron wavepacket directly in the space--time plane.

\begin{figure}[t]
    \centering
    \includegraphics[width=\linewidth]{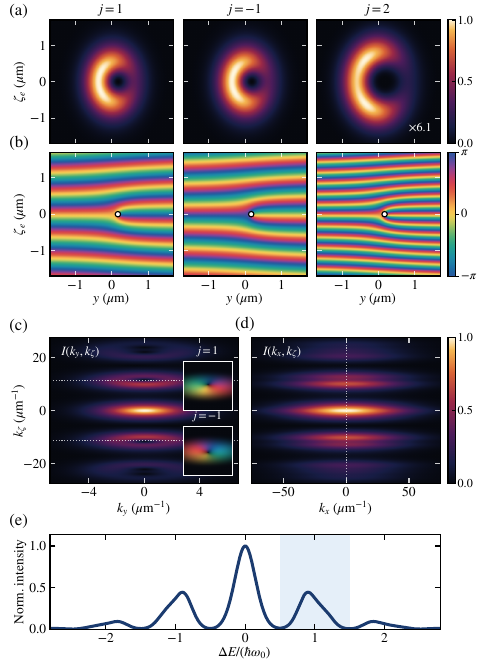}
    \caption{Generation of spatiotemporal electron vortices.
    (a) Real-space probability densities $|\psi_j|^2$ of the electron partial waves in different energy sidebands as functions of $y$ and $\zeta_e$ at $x = 110~{\rm nm}$. The sidebands $j = 1, -1, 2$ are shown from left to right.
    (b) Same as (a) but for phase distributions $\arg\psi_j$. White dots, vortex singularities.
    (c) Momentum-space probability distribution $I(k_y,k_\zeta)$ integrated over $k_x$ (horizontal dotted lines mark $k_\zeta = \pm q_e$, and insets show wave-function phase slices on the $k_x = 0$ plane for $j = 1, -1$) and (d) momentum-space probability distribution $I(k_x,k_\zeta)$ integrated over $k_y$ and centered at $k_x = 0$ (vertical dotted line).
    (e) Electron energy spectrum. The shaded area isolates the $j = 1$ sideband for single-sideband readout.}
    \label{fig:2}
\end{figure}

Then we calculate the electron wavepacket in real space after modulation by the laser field at Stage~A~\cite{SM}. Stimulated absorption and emission of photons in this near-field STOV split the incident electron wavepacket $\Psi_0(\bm{r})$ into discrete photon-number sidebands $\sum_j \psi_j(\bm{r})$,
\begin{equation}
    \psi_j(\bm{r}) = J_j\big(2|G(\bm{r})|\big)\,\ee^{\ii j[\arg G(\bm{r}) + q_e\zeta_e]}\Psi_0(\bm{r}),
    \label{eq:sideband_main}
\end{equation}
where $J_j$ is the $j$th-order Bessel function of the first kind and the integer $j$ denotes the net number of absorbed ($j>0$) or emitted ($j<0$) photons.
Each $j$-photon exchange imprints a space--time topological charge $\ell_e = j\ell_A$ onto the electron envelope.
Because $G$ vanishes at the vortex center, $J_j(0) = 0$ for every $j \neq 0$ and no inelastic transitions occur at the singularity, so the sideband probability densities $|\psi_j|^2$ in Fig.~\ref{fig:2}(a) form rings around a dark center for $j = 1, -1, 2$.
Moreover, because $J_{-j}^2(2|G|) = J_j^2(2|G|)$, both gain and loss sidebands inherit the $y$-axis asymmetry of $|G(y,\zeta_e)|$ in Fig.~\ref{fig:1}(b) and exhibit higher intensity on the $y < 0$ side.
Figure~\ref{fig:2}(b) displays the associated sideband phases $\arg\psi_j$, where the longitudinal carrier phase $jq_e\zeta_e$ combines with the vortex phase $j\arg G$ to form fork-shaped dislocations of order $\ell_e = j\ell_A$.
Photon absorption ($j = 1$) and stimulated emission ($j = -1$) wind in opposite directions and invert the fork orientation, whereas two-photon absorption ($j = 2$) produces a double-pronged dislocation.

Next, we perform a three-dimensional Fourier transform of the modulated wavepacket to calculate the electron wavefunction in momentum space $(k_x, k_y, k_\zeta)$~\cite{SM}.
As shown in Fig.~\ref{fig:2}(c), integration of the three-dimensional momentum probability density over $k_x$ yields the marginal distribution $I(k_y,k_\zeta)$, which exhibits discrete sideband lobes around $k_\zeta = jq_e$ (horizontal dotted lines mark $k_\zeta = \pm q_e$).
Meanwhile, the momentum-space wavefunction phases on the $k_x = 0$ slice (insets) confirm that opposite $\pm 2\pi$ phase circulations persist for $j = 1$ and $j = -1$.
Figure~\ref{fig:2}(d) shows the marginal momentum distribution $I(k_x,k_\zeta)$ integrated over $k_y$ along the direction normal to the mesa surface, whose symmetry around $k_x = 0$ confirms aloof passage without truncation by the mesa surface.
Further integration over both transverse components $(k_x,k_y)$ yields the continuous energy spectrum in Fig.~\ref{fig:2}(e) versus normalized energy change $\Delta E/(\hbar\omega_0)$, where an energy window (shaded area) isolates an individual sideband such as $j = 1$ for single-sideband readout.

However, forked gratings and angular-momentum sorters for transverse electron vortices~\cite{Saitoh2013,Grillo2017,Tavabi2021} act only in the $(x,y)$ plane, while a spatial detector in an electron microscope integrates over arrival time and cannot access the ultrafast $(y,\zeta_e)$ distributions in Figs.~\ref{fig:2}(a) and \ref{fig:2}(b).
Moreover, even though Fig.~\ref{fig:2}(e) resolves discrete photon sidebands, single-stage spectroscopy cannot read out the imprinted topological charge.
This limitation arises because a sign flip $\ell_A \to -\ell_A$ reverses the phase winding but only mirrors each electron sideband across $y \to -y$, so spatial integration over $y$ erases this mirror reflection and leaves the energy spectrum unchanged.

To overcome this difficulty, we introduce Stage~B in Fig.~\ref{fig:1}(a) as a spatiotemporal analyzer to probe this hidden phase via Ramsey-type interferometry~\cite{Priebe_2017,Bucher2024}.
At Stage~B, the second near-field STOV carries topological charge $\ell_B$ and relative optical phase $\phi_R$, and we set the amplitude of its coupling coefficient $G_B^{(\ell_B)}(\bm{r})$ equal to that at Stage~A to facilitate characterization.

In this way, each energy sideband $\psi_j(\bm{r})$ from the interaction at Stage~A can further absorb or emit photons at Stage~B and therefore reaches a final photon order $N$. Coherent summation over all these pathways $j$ gives an electron wave function
\begin{equation}
    \psi_N^{(\ell_B)} \!=\! \sum_j J_{N-j}(2|G_B^{(\ell_B)}|)\,\ee^{\ii(N-j)(\arg G_B^{(\ell_B)} + q_e\zeta_e + \phi_R)}\tilde{\psi}_j,
    \label{eq:ramsey_output}
\end{equation}
where free-space dispersive propagation of each electron energy sideband between these two mesas is included in our three-dimensional simulations, and the propagated wavefunction is denoted by $\tilde{\psi}_j$.

\begin{figure}[!t]
    \centering
    \includegraphics[width=\linewidth]{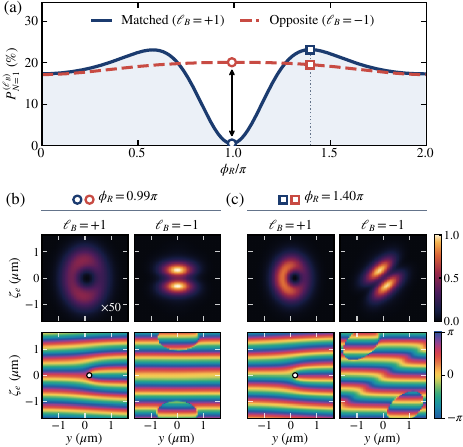}
\caption{Two-stage Ramsey interferometry of spatiotemporal electron vortices.
(a) Probability $P_{N=1}^{(\ell_B)}(\phi_R)$ of the $N = +1$ sideband for analyzers with matched topological charge ($\ell_B = +1$, solid blue) and opposite topological charge ($\ell_B = -1$, dashed red), where open circles and open squares mark the minimum ($\phi_R = 0.99\pi$) and maximum ($\phi_R = 1.40\pi$) of $P_{N=1}^{(+1)}$, respectively.
(b),(c) Probability densities integrated over $x$ (top row) and phase distributions at $x = x_e$ (bottom row, where open circles mark the vortex center) of the $N = +1$ sideband at (b) $\phi_R = 0.99\pi$ and (c) $\phi_R = 1.40\pi$, which correspond to the circle and square markers in (a). The $\ell_B = +1$ panel in (b) has been magnified by $\times 50$ for better visualization.}
    \label{fig:3}
\end{figure}

The spatial integral over $x > 0$ gives the $N$th-order sideband probability $P_N^{(\ell_B)}(\phi_R) = \int_{x>0}|\psi_N^{(\ell_B)}|^2\dd^3\bm{r}$.
As shown in Fig.~\ref{fig:3}(a) for $\ell_A = +1$, a scan of the relative phase $\phi_R$ between the STOVs in the two interaction stages strongly modulates the sideband probability $P_{N=1}^{(\ell_B)}(\phi_R)$ when the analyzer matches the generator charge ($\ell_B = +1$, blue curve), whereas the opposite charge ($\ell_B = -1$, red curve) leaves the sideband probability nearly constant.

Figure~\ref{fig:3}(b) shows the probability density (upper row) and the phase (lower row) of the $N = +1$ sideband after two-stage interaction for different topological charges of the analyzer STOV at $\phi_R = 0.99\pi$, which corresponds to the open circles in Fig.~\ref{fig:3}(a).
For $\ell_B = +1$, the intensity almost vanishes (magnified by $\times 50$ in this panel for visibility), which leaves only the central phase singularity.
By contrast, the $\ell_B = -1$ condition in the right column shows two lobes separated by a dark nodal line across which the phase jumps by $\pi$, with no singularity.

We also present in Fig.~\ref{fig:3}(c) the corresponding intensity and phase of the sideband wavefunction at the maximum $\phi_R = 1.40\pi$ of sideband probability $P_{N=1}^{(+1)}$, as marked by the open squares in Fig.~\ref{fig:3}(a).
At this maximum, $\ell_B = +1$ restores a vortex ring and a unit-charge fork dislocation around the center, while $\ell_B = -1$ rotates both its two bright lobes and its $\pi$ phase jump around the center at nearly unchanged sideband probability.

The physical origin of this topological-charge selectivity lies in interference among the multiphoton pathways $j$ in Eq.~\eqref{eq:ramsey_output}.
Because free-space dispersion across $L_{AB}$ is very weak in our scheme, summation over all intermediate sidebands $j$ combines the Stage-A and Stage-B interactions into an effective coupling $G + \ee^{\ii\phi_R}G_B^{(\ell_B)}$.

If Stage~B matches the topological charge of Stage~A ($\ell_B = \ell_A$), both near fields wind at the same angular rate around the phase singularity and share a spatially uniform relative phase everywhere on the vortex ring.
A scan of $\phi_R$ then modulates the entire ring together.
Near $\phi_R = \pi$, destructive interference between the two stages cancels the net photon exchange and leaves the electron population in the zero-loss peak, which depletes the $N = +1$ sideband in the left column of Fig.~\ref{fig:3}(b).
However, constructive interference of different intermediate sidebands $j$  at the maximum $\phi_R = 1.40\pi$ restores the vortex ring in the left column of Fig.~\ref{fig:3}(c).

By contrast, whenever $\ell_B \neq \ell_A$, the two near fields wind at different rates, so their relative phase changes by $2\pi(\ell_A - \ell_B)$ in one loop around the center.
Each $2\pi$ cycle contains one constructive maximum and one destructive minimum, which breaks the ring into $|\ell_A - \ell_B|$ bright lobes.
Furthermore, changes in $\phi_R$ would merely rotate this lobe pattern around the center and leave the probability nearly unchanged.
For instance, for $\ell_A = +1$ and $\ell_B = -1$, the right columns of Figs.~\ref{fig:3}(b) and \ref{fig:3}(c) show two bright lobes that rotate around the center as $\phi_R$ changes from $0.99\pi$ to $1.40\pi$.
Similarly, a spatially uniform field ($\ell_B = 0$) or an analyzer of the same sign with a different magnitude also produces a nearly flat sideband probability.
High-contrast fringes therefore appear exclusively at $\ell_B = \ell_A$, and this selective readout extends directly to higher topological charges; see Sec.~III of the Supplemental Material~\cite{SM} for the derivation of spatiotemporal Ramsey interferometry and the topological-charge selection rules.

Single-sideband fringes in Fig.~\ref{fig:3} can only identify the topological charge $\ell_A$, yet full characterization of the modulated electron wavepacket, which is a coherent superposition of spatiotemporal vortices across different energy sidebands $j$, requires information on the quantum coherences between these sidebands.
For an analyzer of topological charge $\ell_B$ at Stage~B, these sideband probabilities and inter-sideband quantum coherences are captured by the projected sideband density matrix
\begin{equation}
\rho_{j,j'}^{(\ell_B)} = \!\int_{x>0}\!\dd^3\bm{r}\,\tilde{\psi}_j(\bm{r})\tilde{\psi}_{j'}^*(\bm{r})\,\ee^{-\ii(j-j')(\arg G_B^{(\ell_B)} + q_e\zeta_e)}
    \label{eq:rho_main}
\end{equation}
whose diagonal elements give the sideband probabilities, and whose off-diagonal elements quantify the quantum coherence between sidebands $j$ and $j'$.

\begin{figure}[t]
    \centering
    \includegraphics[width=\linewidth]{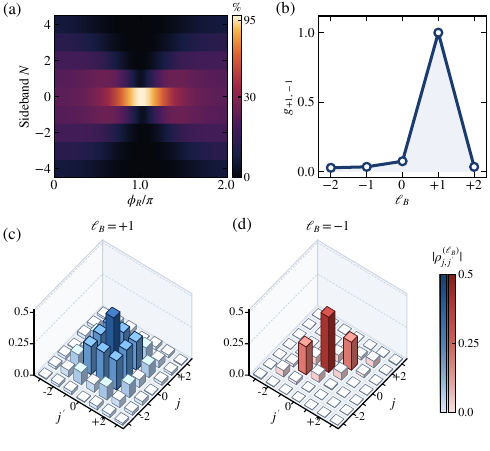}
    \caption{Quantum-state tomography of spatiotemporal electron vortices across multiple energy sidebands.
    (a) Multi-sideband Ramsey spectrogram $P_N^{(+1)}(\phi_R)$ for matched topological charge ($\ell_B = +1$).
    (b) Normalized quantum coherence $g_{+1,-1}^{(\ell_B)}$ between the $j = +1$ and $j = -1$ sidebands versus analyzer charge $\ell_B$.
    (c) Modulus $|\rho_{j,j'}^{(+1)}|$ of the reconstructed sideband density matrix for matched charge ($\ell_B = +1$) and (d) $|\rho_{j,j'}^{(-1)}|$ for opposite charge ($\ell_B = -1$), which failed to reconstruct the coherence elements.}
    \label{fig:4}
\end{figure}

Figure~\ref{fig:4}(a) displays the multi-sideband Ramsey-type spectrogram $P_N^{(+1)}(\phi_R)$ for $\ell_A = \ell_B = +1$.
Near $\phi_R = \pi$, almost the entire population is concentrated in the zero-loss peak $N = 0$, whereas near $\phi_R = 0$ it is distributed across multiple sidebands.
Because each sideband pair $(j, j')$ oscillates at the $(j - j')$th harmonic of $\phi_R$, harmonic analysis of these multi-sideband oscillations can reconstruct $\rho_{j,j'}^{(\ell_B)}$~\cite{Priebe_2017}.
We test the effect of analyzer charge $\ell_B$ through the normalized quantum coherence between the $j = +1$ and $j = -1$ sidebands,
$$
    g_{+1,-1} = \frac{|\rho_{+1,-1}^{(\ell_B)}|}{\sqrt{\rho_{+1,+1}^{(\ell_B)}\rho_{-1,-1}^{(\ell_B)}}}.
$$
As shown in Fig.~\ref{fig:4}(b), $g_{+1,-1}$ reaches unity at $\ell_B = +1$ and drops close to zero for every $\ell_B \neq +1$.
Figure~\ref{fig:4}(c) shows the reconstructed modulus $|\rho_{j,j'}^{(+1)}|$ at $\ell_B = +1$, which achieves $99.7\%$ fidelity with the exact density matrix in Eq.~\eqref{eq:rho_main} and exhibits prominent off-diagonal elements alongside the diagonal ones.
Under the opposite charge ($\ell_B = -1$) in Fig.~\ref{fig:4}(d), the diagonal probabilities remain unchanged, whereas the analyzer fails to reconstruct the off-diagonal quantum coherences across the matrix.
Small nonzero nearest-neighbor elements ($|j - j'| = 1$) persist in Fig.~\ref{fig:4}(d) because the asymmetric amplitude profile of $|G|$ in Fig.~\ref{fig:1}(b) and the elliptical wavepacket profile slightly break rotational symmetry around the center and prevent exact azimuthal cancellation.

This contrast in Figs.~\ref{fig:4}(b)--\ref{fig:4}(d) arises because conservation of transverse orbital angular momentum in each photon exchange entangles the electron energy sidebands with their space--time phase windings.
In Eq.~\eqref{eq:rho_main}, sidebands $j$ and $j'$ carry topological charges $j\ell_A$ and $j'\ell_A$ while the Stage-B phase factor contributes $-(j - j')\ell_B$, so each pair $(j, j')$ retains a residual azimuthal phase winding of $(j - j')(\ell_A - \ell_B)$ around the vortex center.
For a nonzero analyzer charge ($\ell_B \neq 0$), any mismatch $\ell_B \neq \ell_A$ leaves a nonzero winding $(j - j')(\ell_A - \ell_B)$ that suppresses the off-diagonal quantum coherences ($j \neq j'$), whereas exact matching ($\ell_B = \ell_A$) cancels the residual winding simultaneously for all pairs $(j, j')$ and recovers the full inter-sideband quantum coherences.
Likewise, for a spatially uniform field at Stage~B ($\ell_B = 0$), the uncompensated $(j - j')\ell_A$ phase winding averages out under spatial integration and strongly suppresses the off-diagonal quantum coherences as well; see Sec.~IV of the Supplemental Material~\cite{SM} for the derivation of the projected sideband density matrix and the tomographic reconstruction algorithm.

In conclusion, we have theoretically demonstrated the generation and characterization of spatiotemporally twisted electron vortices. Our results provide an important implication that any spatiotemporal optical phase structure could be inherited by free electrons through coherent electron-photon interaction. In our characterization scheme, we retrieve not only the topological charge of the spatiotemporal electron vortices, but also the multi-sideband electron density matrix with $99.7\%$ fidelity in the transverse orbital angular momentum basis. Our design is compact and does not require any high-precision nanolithography, so that it can be employed directly in realistic free-electron experimental platforms, such as electron microscopes and electron diffraction setups. We envision that this work can be directly extended to electron beams with three-dimensional topological structures, which is widely interested in the field of free-electron quantum optics~\cite{li2026rmp,Ruimy2025}.

\begin{acknowledgments}
This work is supported by the National Key R\&D Program (No.~2022YFA1604301), the Natural Science Foundation of China (Nos.~12334013 and 124B2077), and the Fundamental and Interdisciplinary Disciplines Breakthrough Plan of the Ministry of Education of China (JYB2025XDXM01).
\end{acknowledgments}

\bibliography{apssamp}

\end{document}